%% file: preprint-up-to-date.tex
\documentclass[11pt]{article}

\PassOptionsToPackage{dvipsnames,table}{xcolor}

\usepackage[preprint]{acl}
\usepackage{times}
\usepackage{latexsym}
\usepackage[T1]{fontenc}
\usepackage[utf8]{inputenc}
\usepackage{microtype}
\usepackage{graphicx}
\usepackage{enumitem}
\usepackage{algpseudocode}
\usepackage{amsmath}
\usepackage{algorithm}
\usepackage{adjustbox}
\usepackage[most]{tcolorbox}
\usepackage{booktabs}
\usepackage{tabularx}
\usepackage{array}
\usepackage{makecell}
\usepackage{arydshln}
\usepackage{float}
\usepackage[nohypertypes={acronym,main}]{glossaries}
\usepackage{cleveref}
\usepackage{multirow}
\usepackage[table]{xcolor}
\usepackage{array,booktabs,tabularx}
\definecolor{catalogGreen}{HTML}{7EA6E0}

\definecolor{codeboxtitle1}{HTML}{DAE7FD}
\definecolor{codeboxtitle2}{HTML}{EEEEEE}
\definecolor{codeboxtitle3}{HTML}{FFE6CB}
\definecolor{devgold}{HTML}{D89C04}

\newtcolorbox{dptsbox1}[1]{
  enhanced,
  colback=white,
  colframe=black!55,
  colbacktitle=codeboxtitle1,
  coltitle=black,
  title={#1},
  fonttitle=\bfseries\scriptsize,
  boxrule=0.5pt,
  arc=1.5pt,
  outer arc=1.5pt,
  left=4pt,
  right=4pt,
  top=3pt,
  bottom=3pt,
  boxsep=1pt,
  before skip=0pt,
  after skip=0pt,
  width=\linewidth
}

\newtcolorbox{dptsbox2}[1]{
  enhanced,
  colback=white,
  colframe=black!55,
  colbacktitle=codeboxtitle2,
  coltitle=black,
  title={#1},
  fonttitle=\bfseries\scriptsize,
  boxrule=0.5pt,
  arc=1.5pt,
  outer arc=1.5pt,
  left=4pt,
  right=4pt,
  top=3pt,
  bottom=3pt,
  boxsep=1pt,
  before skip=0pt,
  after skip=0pt,
  width=\linewidth
}

\newtcolorbox{dptsbox3}[1]{
  enhanced,
  colback=white,
  colframe=black!55,
  colbacktitle=codeboxtitle3,
  coltitle=black,
  title={#1},
  fonttitle=\bfseries\scriptsize,
  boxrule=0.5pt,
  arc=1.5pt,
  outer arc=1.5pt,
  left=4pt,
  right=4pt,
  top=3pt,
  bottom=3pt,
  boxsep=1pt,
  before skip=0pt,
  after skip=0pt,
  width=\linewidth
}

\newtcolorbox{rqanswer}{
  breakable,
  enhanced,
  colback=gray!5!white,
  colframe=gray!70!black,
  boxrule=0.4pt,
  arc=2pt,
  left=6pt,
  right=6pt,
  top=2pt,
  bottom=2pt,
  fontupper=\small,
}

\makeglossaries
\newcommand{\glscite}[2]{%
  \ifglsused{#1}%
    {\gls{#1}~\citep{#2}}%
    {\acrlong{#1} (\acrshort{#1}; \citealp{#2})\glsunset{#1}}%
}

\newacronym{rag}{RAG}{Retrieval Augmented Generation}
\newacronym{cot}{CoT}{Chain-of-Thoughts}
\newacronym{tot}{ToT}{Tree-of-Thoughts} 
\newacronym{dpts}{DPTS}{Dynamic Parallel Tree Search} 
\newacronym{nlp}{NLP}{Natural Language Processing}

\newacronym[plural=CFTs,firstplural={calls for tender (CFTs)}]{cft}{CFT}{call for tender}

\newacronym[
  plural=SPCs,
  longplural={sustainable procurement criteria},
  firstplural={sustainable procurement criteria (SPCs)}
]{spc}{SPC}{sustainable procurement criterion}

\newacronym[
  plural=ALs,
  longplural={ambition levels},
  firstplural={ambition levels (ALs)}
]{al}{AL}{ambition level}

\newacronym[plural=GGS,firstplural={groups of goods and services (GGS)}]{ggs}{GGS}{group of goods and services}

\newacronym[plural=AAs,firstplural={areas of actions (AAs)}]{aoa}{AA}{area of action}

\newacronym[
  plural=ACs,
  longplural={Award Criteria},
  firstplural={Award Criteria (ACs)}
]{ac}{AC}{Award Criterion}

\newacronym[
  plural=SCs,
  longplural={Selection Criteria},
  firstplural={Selection Criteria (SCs)}
]{sc}{SC}{Selection Criterion}

\newacronym[plural=PCs,firstplural={Participation Conditions (PCs)}]{pc}{PC}{Participation Condition}

\newacronym[plural=TSs,firstplural={Technical Specifications (TSs)}]{ts}{TS}{Technical Specification}

\newacronym[plural=LLMs,firstplural={Large Language Models (LLMs)}]{llm}{LLM}{Large Language Model}

\newacronym[plural=CPVs,firstplural={Common Procurement Vocabularies (CPVs)}]{cpv}{CPV}{Common Procurement Vocabulary}

\newacronym[plural=NLIs,firstplural={Natural Language Inferences (NLIs)}]{nli}{NLI}{Natural Language Inference}

\newacronym[plural=UIs,firstplural={User Interfaces (UIs)}]{ui}{UI}{User Interface}

\newacronym[plural=PDs, longplural=Products]{pd}{PD}{Product}
\newacronym[plural=FOs, longplural=Foods]{fo}{FO}{Food}
\newacronym[plural=FNs, longplural=Furniture]{fn}{FN}{Furniture}
\newacronym[plural=LMs, longplural=Illumination]{lm}{LM}{Illumination}
\newacronym[plural=TRs, longplural=Transportation]{tr}{TR}{Transportation}
\newacronym[plural=CSs, longplural=Construction]{cs}{CS}{Construction}
\newacronym[plural=PSs, longplural=Printing Services]{ps}{PS}{Printing Service}
\newacronym[plural=CDs, longplural=Communication Devices]{cd}{CD}{Communication Device}

\newacronym{ppa}{PPA}{Federal Act on Public Procurement}
\newacronym{iapp}{IAPP}{Intercantonal Agreement on Public Procurement}
\newacronym
  {foen}
  {FOEN}
  {Federal Office for the Environment}

\newacronym
  {gpp}
  {GPP}
  {Green Public Procurement}

\newacronym[
  plural=SDGs,
  longplural={Sustainable Development Goals of the United Nations},
  firstplural={Sustainable Development Goals of the United Nations (SDGs)}
]{sdg}{SDG}{Sustainable Development Goal of the United Nations}

\newacronym{swc}{SWC}{Swiss Constitution}
\newacronym{seco}{SECO}{State Secretariat for Economic Affairs}

\newcommand{\grips}{\includegraphics[width=1em]{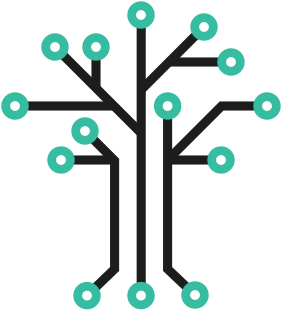}}

\newcommand{\liri}{\includegraphics[width=2.5em]{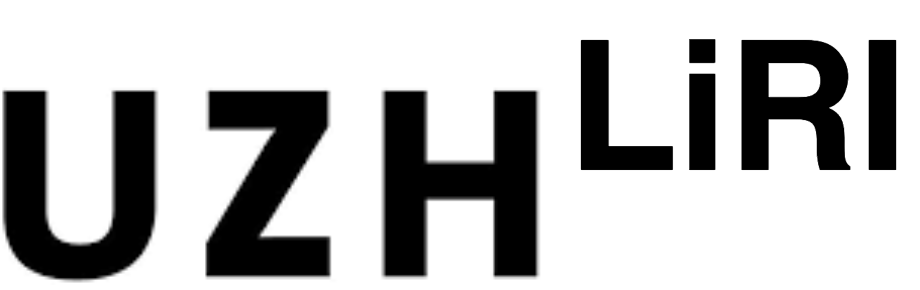}}

\newcommand{\ifi}{\includegraphics[width=2.2em]{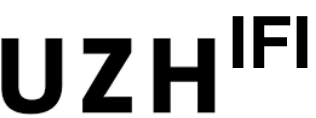}}

\newcommand{\bfh}{\includegraphics[width=0.5em]{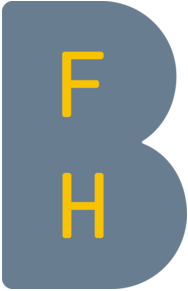}}

\newcommand{\unib}{\includegraphics[width=1em]{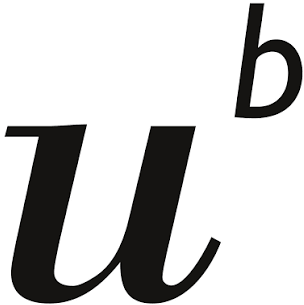}}

\author{%
  \mdseries
  \adjustbox{max width=\textwidth}{%
    \begin{tabular}{@{}c@{}}
      \textbf{Yingqiang Gao}$^{\,\liri}$ \hspace{0.1em}
      \textbf{Niklas Schmidt}$^{\,\ifi}$ \hspace{0.1em}
      \textbf{Luca Rolshoven}$^{\,\bfh,\,\unib}$ \hspace{0.1em}
      \textbf{Veton Matoshi}$^{\,\bfh}$ \hspace{0.1em}\\
      \textbf{Jeremy Austin Jan}$^{\,\bfh}$ \hspace{0.1em}
      \textbf{Matthias Stürmer}$^{\,\bfh,\,\unib}$ \hspace{0.1em}
      \textbf{Gerold Schneider}$^{\,\liri}$ \hspace{0.1em}
      \textbf{Tilia Ellendorff\,}\textsuperscript{*}$^{\,\liri}$
      \\[0.5em]
      $^{\liri}$\,Linguistic Research Infrastructure, University of Zurich, Switzerland \\
      $^{\ifi}$\,Department of Informatics, University of Zurich, Switzerland \\
      $^{\bfh}$\,Institute for Public Sector Transformation, Bern University of Applied Sciences, Switzerland \\
      $^{\unib}$\,Digital Sustainability Group, University of Bern, Switzerland
      \\[0.5em]
      \texttt{\{first\_name.last\_name\}@uzh.ch/bfh.ch/unibe.ch}
    \end{tabular}%
  }%
}

\title{
\hspace{-1em}
    \begin{minipage}{2em}
        \centering
        \grips
    \end{minipage}
    \hspace{-1.8em}
    \begin{minipage}{\textwidth}
        \centering
        \raisebox{-1.8\height}{
        \shortstack{\textsc{GRIPS}: Evidence-grounded RAG for Sustainable Public Procurement
        }
        }
    \end{minipage}
    \vspace{-1.0em}
}

\begin{document}
\maketitle

\begingroup
\renewcommand{\thefootnote}{\fnsymbol{footnote}}
\footnotetext[1]{Corresponding author.}
\endgroup

\begin{abstract}
    Sustainable public procurement requires evidence-based sustainability criteria, yet drafting them remains manual, time-consuming, and difficult to standardize across groups of goods and services. We present \textsc{GRIPS} (\textbf{G}rounded \textbf{R}etrieval \textbf{I}n \textbf{P}rocurement \textbf{S}ustainability), an accessible retrieval-augmented generation framework that assists procurement experts in drafting criteria grounded in authoritative documents. \textsc{GRIPS} integrates hierarchical document ingestion, hybrid retrieval, cross-encoder re-ranking, and adaptive evidence verification. We compare eight generation strategies spanning direct in-context prompting, Chain-of-Thought reasoning, and Tree-of-Thought search, including retrieval-grounded planning tailored to hierarchical procurement criteria. We evaluate this framework through a case study using Swiss national sustainability recommendations. Our evaluation combines LLM-as-a-Judge with assessment by native German-speaking procurement researchers to measure evidence-grounding, completeness, diversity, and correctness. Across multiple groups of goods and services, direct in-context prompting outperforms more elaborate reasoning strategies, while the evidence-grounding retrieval pipeline substantially improves factual grounding and practical applicability. These findings offer a systematic study of accessible RAG for sustainable procurement and inform knowledge-intensive professional drafting.

    \begin{minipage}{\columnwidth}
\centering


\hspace{-3em}
\raisebox{-0.15cm}{\includegraphics[height=0.5cm]{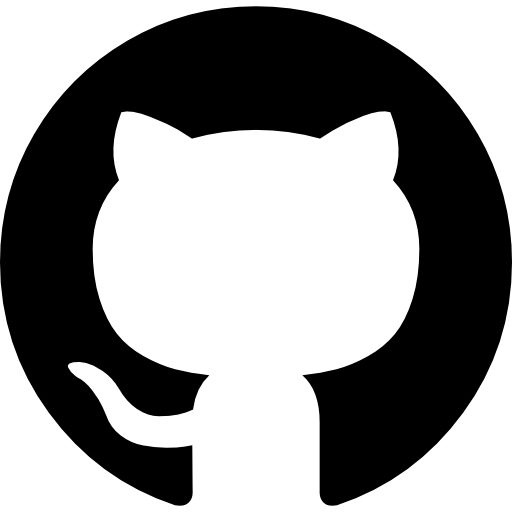}}~
\href{https://github.com/digital-sustainability/GRIPS}{\textcolor{gray}{Code and Data}}

\end{minipage}
\end{abstract}

\section{Introduction}



\input{tables/sheet-example}

Public procurement requires contracting authorities to translate regulations and sustainability guidelines into measurable sustainability requirements that can then be integrated into Call for Tenders (CFTs; \citet{andersson2025assessing, andhov2025leveraging}). This process is largely manual, requiring procurement experts to search across heterogeneous reference documents, including legislation, technical standards, ecolabel specifications, and best-practice guidelines \cite{gao2026generating}. Moreover, there are specific requirements for each \gls{ggs}. A \gls{ggs} denotes a procurement category that bundles goods and/or services with similar characteristics and sustainability requirements, such as \emph{Food}, \emph{Furniture}, or \emph{Road Transport}, etc. As the number of these sources continues to expand due to new demands, collecting and cataloging evidence-based sustainability requirements has become increasingly time-consuming and difficult to standardize across different \glspl{ggs} \cite{matoshi2024zero, rolshoven2025identifying}.

As shown in Table~\ref{tab:example_food_catalog_two_areas}, a viable cataloging strategy is for each \gls{ggs} to compile pertinent sustainability requirements into spreadsheet-like catalogs consisting of three main categories, namely \emph{area of actions} (\emph{\glspl{aoa}}), \emph{sustainable procurement criteria} (\emph{\glspl{spc}}) and \emph{ambition level} (\emph{\gls{al}}). An \emph{\gls{aoa}} denotes a thematic sustainability field within a \gls{ggs} that groups related \glspl{spc}. A \gls{spc} is the formulation of a concrete, verifiable sustainability requirement that can be incorporated into a procurement procedure. An \gls{al} specifies the degree of sustainability performance required by a \gls{spc}, distinguishing between \emph{Basic}, \emph{Good}, and \emph{Best}, which represent progressively more demanding levels of performance. Finally, each \gls{spc} can be associated with one or more of the following sustainability dimensions: \emph{economic}, \emph{ecological}, or \emph{social}.

\begin{figure*}
 \includegraphics[width=\textwidth]{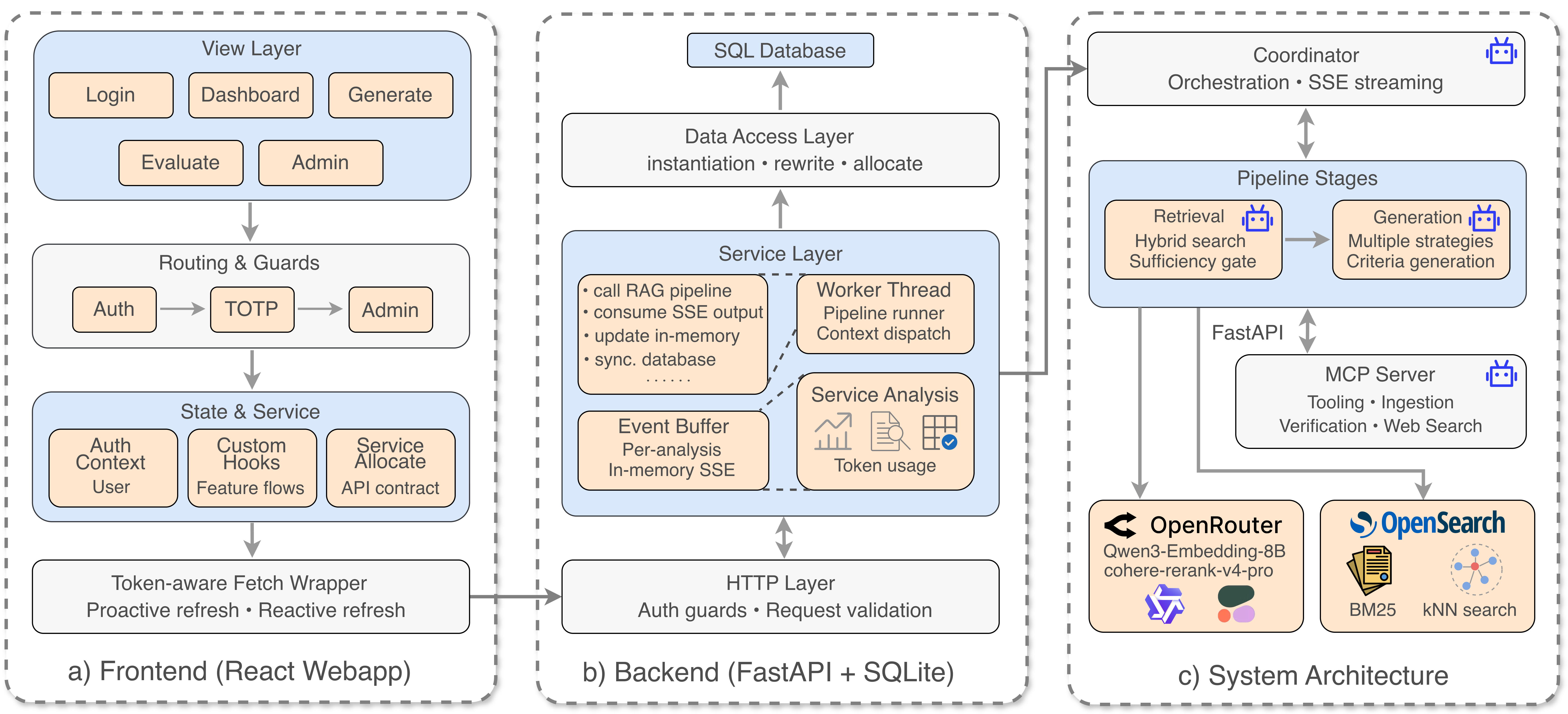}
  \caption{System overview of \textsc{GRIPS}, an agentic retrieval-augmented generation system for generating and evaluating sustainable procurement criteria across multiple public groups of goods and services. 
  }
  \label{fig:teaser}
\end{figure*}

Recent advances in \glspl{llm} enable models to iteratively retrieve, verify, plan, and refine intermediate results through tool use \cite{sumers2023cognitive, schick2023toolformer, wang2024survey}. Although these workflows have shown promise for reasoning and software engineering, their effectiveness for retrieval-grounded document authoring remains largely unexplored. In particular, it is unclear how different reasoning paradigms influence generation quality under a shared retrieval pipeline.

We present \textsc{GRIPS} (see Figure~\ref{fig:teaser}), an accessible  RAG framework for sustainable public procurement. \textsc{GRIPS} integrates hierarchical document ingestion, hybrid sparse-dense evidence retrieval, cross-encoder re-ranking, evidence verification, and configurable generation strategies. Beyond the accessible framework, we compare eight generation strategies for \glspl{spc}, thereby isolating the impact of our proposed strategies on retrieval-grounded generation.
We evaluate \textsc{GRIPS} on a curated corpus of Swiss and European procurement documents across multiple procurement \glspl{ggs}. Generation quality is assessed using both an LLM-as-a-Judge framework \cite{zheng2023judging} and human evaluation by procurement researchers, measuring grounding, procurement specificity, completeness, diversity, and practical usefulness.
Our contributions are the following: 
\begin{itemize}[left=0pt, nosep]
    \item We propose \textsc{GRIPS}, an accessible RAG framework that unifies retrieval, generation, and verification in one pipeline for drafting \glspl{spc} catalogs;
    \item We compare eight strategies for retrieval-grounded \glspl{spc} generation, providing insights into the trade-offs between in-context prompting, Chain-of-Thought reasoning, and Tree-of-Thought planning;
    \item We develop an evaluation protocol combining automatic and human assessment, providing a multidimensional analysis of system quality beyond conventional text-generation metrics;
    \item We demonstrate that an agentic retrieval pipeline enables more effective knowledge-intensive document drafting, suggesting a broader role for agentic RAG beyond traditional question answering.
\end{itemize}

Using sustainable public procurement as a realistic knowledge-intensive application, we study three research questions:
\paragraph{RQ1.} How does the choice of generation strategy affect the quality of the resulting \glspl{spc}?

\paragraph{RQ2.} Does drafting with GRIPS reduce the human effort as well as associated cost while maintaining good performance?

\paragraph{RQ3.} To what extent are the generated \glspl{spc} grounded in their cited source documents, and what types of unsupported content account for the remaining grounding errors?

\section{Methodology}

\subsection{Document Ingestion}
\label{sec:ingestion}

Following \citet{gao2026generating}, we use the same dataset and extend it to 13 \glspl{ggs}, comprising the Swiss Toolbox for Sustainable Procurement\footnote{\url{https://woeb.swiss/de/toolbox}.}  and the European Commission's Green Public Procurement (EU-GPP) documents.\footnote{\url{https://ec.europa.eu/environment/gpp/eu_gpp_criteria_en.htm}.} The ultimate task is to generate a structured Excel spreadsheet comprising \glspl{aoa}, \glspl{spc}, and \glspl{al}, to provide the procurement officers with an actionable template of possible sustainable procurement criteria for a given \glspl{ggs}.

Our document ingestion pipeline transforms the reference documents into structure-aware units for hybrid retrieval. These documents frequently contain nested headings, footnotes, lists, and tables whose interpretation depends on their surrounding document structure. We therefore use hierarchical chunking rather than splitting documents solely by pages, sentences, or fixed character windows.

We parse each document using Docling's \texttt{HybridChunker} \cite{auer2024docling}, which combines structural segmentation with a maximum chunk size of 1,000 tokens. The parser preserves the enclosing heading hierarchy for each chunk, allowing passages with similar wording but different functions, such as mandatory requirements and non-binding examples, to remain distinguishable. The resulting section heading is stored as metadata and prepended to the text used for retrieval.


Each chunk is then embedded using the pre-trained universal text embedder model \texttt{Qwen3-Embedding-8B} \cite{zhang2025qwen3} and stored in an OpenSearch \cite{opensearch} index supporting both dense semantic search and BM25 sparse retrieval. The indexed record contains the raw text chunk, dense embedding, source document, page number, section heading, element type, document-relative position, and a stable identifier derived from the chunk text. For a structurally parsed text chunk $d$, the embedding input $x_d$ is defined as
\begin{equation}
    x_d =
    \begin{cases}
       \text{Concat} (\mathcal{H}_d, \,\mathcal{T}_d,\, t_d)
        & \text{if } e_d = \emph{table},\\
        \text{Concat}(\mathcal{H}_d, \, t_d)
        & \text{otherwise},
    \end{cases}
\end{equation}
where $t_d$ is the chunk text, $\mathcal{H}_d$ is its enclosing section heading, $e_d$ is its element type, $\mathcal{T}_d$ is the table, and $\text{Concat}(\cdot)$ denotes order-preserving textual concatenation. 

As a fallback for documents that cannot be reliably processed by the structural parser, the complete document PDF is transcribed into Markdown by a long-context language model and divided into overlapping 1,000-token windows. Both ingestion paths produce the same indexed schema, allowing the downstream retrieval and generation components to operate independently of the document parser.

\subsection{Context Retrieval}
\label{sec:retrieval}

Given a user query $q$ and its \gls{ggs}, \textsc{GRIPS} retrieves evidence from three parallel pools: 1) \gls{ggs}-specific reference documents, 2) cross-\gls{ggs} guidance, and optionally 3) user-uploaded documents. The separation ensures that broadly applicable sustainability requirements are not overshadowed by \gls{ggs}-specific material. Duplicate chunks appearing in multiple pools are removed.

Each pool applies hybrid sparse--dense retrieval. First, sparse retrieval using BM25 finds chunks containing exact procurement terminology, such as standards, ecolabels, and legal expressions. Then, for dense retrieval, the query and document chunks are encoded into vector representations $\mathbf{e}_q$ and $\mathbf{e}_d$. 
Their semantic relevance is measured using cosine similarity. We fuse their rankings using Reciprocal Rank Fusion (RRF; \citet{cormack2009reciprocal}). For a candidate chunk $d$, the fused ranking score is
\begin{equation}
s_{\mathrm{RRF}}(d) = \sum_{r\in\{\mathrm{sparse}, \mathrm{dense}\}} \frac{1}{k_r+\operatorname{rank}_{r}(d)},
\end{equation}
where $\operatorname{rank}_{r}(d)$ is the position of $d$ in ranking $r$, and $k_r$ is a ranking constant. This rank-based formulation avoids manually calibrating heterogeneous lexical and vector similarity scores.

The candidates with the highest RRF ranks are subsequently reranked using a cross-encoder. Given the query--chunk pair $(q,d)$, we use a pre-trained reranker $r_\theta$\footnote{\texttt{cohere/rerank-4-pro} through OpenRouter API.} to assign a reranking score
\begin{equation}
s_{\mathrm{rerank}}(q,d)
=
r_{\theta}\!\left(\text{Concat}([\texttt{CLS}], q, [\texttt{SEP}], d\right)),
\end{equation}
where $r_{\theta}$ jointly encodes the query and chunk. Each retrieval pool initially returns twice its final evidence budget, after which the reranker retains the top 35 \gls{ggs}-specific chunks and the top 10 cross-\gls{ggs} chunks. Finally, \textsc{GRIPS} applies an evidence-sufficiency gate before generation. Let $\mathcal{D}_q$ denote the final retrieved evidence; we define its aggregate retrieval confidence as
\begin{equation}
\mathrm{Confidence}(q,\mathcal{D}_q)
= \frac{1}{|\mathcal{D}_q|} \sum_{d\in\mathcal{D}_q} s_{\mathrm{rerank}}(q,d).
\end{equation}

If $\mathrm{Confidence}(q,\mathcal{D}_q)$ falls below a configurable threshold for hybrid search, an LLM-based verifier assesses whether the retrieved evidence adequately covers the requested procurement \gls{ggs} and sustainability dimensions. When the context is judged insufficient, \textsc{GRIPS} invokes an external web-search agent and adds the newly obtained evidence to a transient, query-specific retrieval pool.

\raggedbottom

\subsection{Grounded Generation}
\label{sec:grounded-generation}

\input{figures/alg-DPTS-new}

Given the retrieved evidence $\mathcal{D}_q$, \textsc{GRIPS} generates a structured catalog
\begin{equation}
\mathcal{Y}
=
\left\{
\left(
h_i,
\left\{
\left(
p_{ij},
\mathbf{a}_{ij}
\right)
\right\}_{j=1}^{m_i}
\right)
\right\}_{i=1}^{n},
\end{equation}
where $h_i \in H$ denotes an \gls{aoa}, $p_{ij} \in P_i$ a
\gls{spc}, and
\begin{equation}
    \mathbf{a}_{ij}=(a^{\mathrm{Basic}}_{ij},
a^{\mathrm{Good}}_{ij},
a^{\mathrm{Best}}_{ij}) 
\end{equation}
its three \glspl{al}. Each \gls{aoa} may be associated with multiple specifically grounded sustainable procurement criteria. We compare eight strategies using three \gls{llm} reasoning approaches: two in-context strategies \cite{brown2020language}, two \gls{cot} strategies, and four \gls{tot} strategies. All strategies receive the same retrieved evidence and produce the same output schema.

\paragraph{\textbf{In-context generation}.}
The \emph{standard} strategy verifies evidence before generation. A coordinator agent first constructs generation--evidence pairs
$\{(g_\ell,d_\ell)\mid d_\ell\in\mathcal{D}_q\}$,
which are checked against their cited chunks. Web-derived generations additionally undergo a validity check verifying that their URLs resolve to reachable resources. Unsupported generations are discarded, and retrieval is repeated with a rewritten query when insufficient\footnote{We set this hyperparameter to 3 or less for \glspl{spc}.} verified generations remain. The final catalog is produced in a single API call over the surviving pairs. The \emph{reduced} strategy reverses this order: the model generates directly from the raw retrieved chunks, after which each output generation is checked against its cited evidence and unsupported generations are removed. The two variants therefore compare pre-generation and post-generation grounding.

\input{figures/ToT-variants}

\paragraph{\textbf{Chain-of-Thought generation}.}
The \gls{cot} strategies use the raw retrieved chunks and generate the complete catalog in one API call, but prescribe different traversal orders over the hierarchy. The \textit{top-down} strategy follows
\begin{equation}
\mathcal{D}_q
\rightarrow
\{h_i\}
\rightarrow
\{p_{ij}\}
\rightarrow
\{\mathbf{a}_{ij}\},
\end{equation}
first fixing the \glspl{aoa} and then deriving \glspl{spc} and \glspl{al} beneath them. The \textit{bottom-up} strategy follows
\begin{equation}
\mathcal{D}_q
\rightarrow
\{p_{ij}\}
\rightarrow
\{\mathbf{a}_{ij}\}
\rightarrow
\{h_i\},
\end{equation}
letting the evidence-supported \glspl{spc} determine the grouping for the areas of action. This comparison tests whether the procurement taxonomy should constrain generation from the outset or emerge from the generated \glspl{spc}. 

\paragraph{\textbf{Tree-of-Thought generation}.}
The ToT strategies formulate catalog construction as search over partial solutions (see Figure~\ref{fig:ToT-strategies}). For a state $c_t$, the generator agent proposes $k$ candidate successors
\begin{equation}
\mathcal{C}_{t+1}
=
\textsc{Expand}_{\pi_\theta}
(c_t,\mathcal{D}_q,k),
\end{equation}
where $\textsc{Expand}_{\pi_\theta}$ denotes the candidate generation conducted by the generator $\pi_\theta$, and $\mathcal{C}_{t+1}$ is the set of candidate successor states. Each candidate $c\in\mathcal{C}_{t+1}$ extends the current catalog by one reasoning unit, for example a candidate \gls{aoa}, a \gls{spc} under an existing \gls{aoa}, or an \gls{al} triplet for a \gls{spc}. An evaluator agent assigns each candidate a score $s$.

We propose several \gls{tot} search strategies. The \emph{breadth-first} strategy performs canonical level-wise beam search. It first samples and votes over candidate sets of \glspl{aoa}, then proposes and scores \glspl{spc} for each retained \gls{aoa}, and finally generates multiple \gls{al} triplets for each criterion and keeps the best. The \emph{bundled} strategy preserves the same topology but scores all candidates for an \gls{aoa} jointly, reducing the number of API calls. The \emph{reverse} strategy performs bottom-up tree search: criteria are generated under $\mathcal{D}_q$, their \glspl{al} are conditioned on their cited evidence, and the \glspl{aoa} are recovered by semantic clustering. The \emph{depth-first} strategy (see Figure~\ref{fig:dpts-thresholds}) processes the \glspl{aoa} sequentially and uses adaptive pruning inspired by \glscite{dpts}{ding2025dynamic}. Each criterion receives a score $s\in[1,10]$ and is classified using an early-stop threshold $\theta_{\mathrm{es}}$ and a deep-seek threshold $\theta_{\mathrm{ds}}$:
\begin{equation}
\label{eq:classify}
\operatorname{\textsc{Classify}}(s)
=
\begin{cases}
\textsc{Exploit}, & s \geq \theta_{\mathrm{ds}},\\
\textsc{Explore}, & \theta_{\mathrm{es}} \leq s < \theta_{\mathrm{ds}},\\
\textsc{Stop}, & s < \theta_{\mathrm{es}}.
\end{cases}
\end{equation}
\textsc{Exploit} nodes receive several candidate ambition triplets, \textsc{Explore} nodes receive one triplet with at most one additional deep-seek attempt, and \textsc{Stop} nodes are discarded. Separate score histories are maintained for the \gls{spc} and \glspl{al}, allowing their thresholds to adapt independently as the traversal proceeds (see Algorithm~~\ref{alg:dpts-dfs} in Appendix~\ref{sec:alg}).

To stabilize adaptive pruning on integer-valued evaluator scores, we replace the post-warm-up running maximum used in the original \gls{dpts} with the 80th percentile, enforce a minimum gap between $\theta_{\mathrm{es}}$ and $\theta_{\mathrm{ds}}$, clamp the upper threshold $U=10$, and limit deep seeking to one additional generation.

\section{Evaluation}

\subsection{Automatic Evaluation}
\label{sec:auto-eval}

We evaluate the generated catalogs using an LLM-as-a-Judge protocol \cite{zheng2023judging}. Each generated \gls{spc} is scored independently on five dimensions: \emph{factual correctness}, \emph{completeness}, \emph{verifiability}, \emph{formal quality}, and \emph{source grounding}. Factual correctness measures whether the \gls{spc} is appropriate for
sustainable public procurement in Switzerland and relevant to the target \gls{ggs}. Completeness assesses whether it specifies what is required, why the requirement matters, and how compliance can be demonstrated. Verifiability measures whether the proposed evidence, such as certificates, reports, or self-declarations, enables objective comparison between bids.
Formal quality captures professional and formally appropriate wording. Source grounding measures whether the substantive claims and threshold values can be traced to the source chunks cited by the generated row. Each dimension receives an score from 1 (\emph{unsatisfactory}) to 5 (\emph{excellent}) together with a short justification. To reduce leniency and mid-scale drift, the prompt includes explicit anchors for all five scores and a calibration rule: when the judge identifies a substantive defect, such as a missing verification procedure or an unsupported requirement, it must assign a score of at
most 2. A score of 3 or higher is permitted only when the criterion is practically usable despite potential minor weaknesses.

\paragraph{\textbf{\gls{spc}- and catalog-level scoring}.}
We score each generated catalog once, using one independent judge call per \gls{spc} and one additional catalog-level call for diversity assessment. The judge receives the generated row and, in a separate context block, the source chunks cited by that row. The source block is used only for the grounding dimension; the remaining dimensions are judged from the \gls{spc} itself, preventing rich source context from inflating the perceived quality of an otherwise weak formulation. When no cited chunks are available, the grounding score is recorded as missing rather than treating potential citation failures as evidence of incorrectness.
\gls{spc}-level scores do not capture redundancy among each other. We therefore add a catalog-level diversity score on the same five-point scale. The judge is shown the \gls{aoa} and \gls{spc} text of every row and assesses whether the catalog covers distinct sustainability topics or repeatedly expresses the same requirement. The score is capped at 3 whenever the judge identifies concrete duplication. We compute the score as the average over dimensions for each \gls{spc}.

%

\paragraph{\textbf{Judge stability}.}
We assess the stability of the judge by evaluating one fixed catalog ten times. To see how large these moves are, we take the mode of each \gls{spc}, i.e., the value returned by most of the ten runs, and count how far the individual runs fall from it (see Figure~\ref{fig:llm-stability} in Appendix~\ref{sec:stability}). Across all dimensions and \glspl{spc}, roughly 76.0\% of the scores match the per-\gls{spc} consensus, 23.1\% differ by one point, and only 1.2\% differ by more than one point. Because the score distribution is concentrated near the upper end of the scale, we report ordinally weighted Gwet's AC2 as the primary reliability coefficient \cite{gwet2008computing}. The overall agreement is $0.91$ with a 95\% confidence interval of $[0.89,0.94]$, while the dimension-level coefficients range from $0.88$ to $0.97$. Although a Friedman test  \cite{friedman1937use} detects a small run-specific leniency effect ($\chi^2 = 41.5$, $p < 0.001$), the standard deviation of the run-level means is only $0.11$. We therefore score each generated catalog once in the main comparison.

\paragraph{\textbf{Experimental protocol}.}
We compare the eight generation strategies (i.e., two in-context, two \gls{cot}, four \gls{tot}) across 13 \glspl{ggs}, i.e., \textit{construction sites}, \textit{building construction}, \textit{civil engineering and infrastructure}, \textit{lighting and electrical appliances}, \textit{printing services}, \textit{food and catering}, \textit{green spaces}, \textit{IT software}, \textit{information and communication technology}, \textit{furniture}, \textit{paper and stationery}, \textit{road transport}, and \textit{electricity}. For each \gls{ggs}, every strategy produces one catalog, yielding a complete block design in which strategies are treatments and \glspl{ggs} are blocks. All agents use a Gemini Flash model,\footnote{\texttt{google/gemini-3.1-flash-lite-preview} through OpenRouter API.} while judging is performed by the separate Claude model\footnote{\texttt{anthropic/claude-sonnet-5} through OpenRouter API.} to reduce self-enhancement bias. All strategies use the same prompt template, retrieval corpus, and retrieval configuration. The \gls{ggs} and cross-\gls{ggs} retrieval budgets are 35 and 10 chunks, respectively, with twice as many candidates retrieved before cross-encoder reranking. No user-uploaded documents or additional URLs are supplied during the experiment.

\paragraph{\textbf{Statistical analysis}.}
We compare strategies using the overall catalog score, the five individual rubric dimensions, and the catalog-level diversity score. Because these scores are bounded, discrete, and observed over 13 \glspl{ggs}, we use rank-based non-parametric tests by first applying the Friedman test and then reporting Kendall's $W$ \cite{kendall1939problem} as an effect size. The asymptotic result is verified with a permutation test that shuffles strategy labels within \glspl{ggs}. When the omnibus test is significant, we use the Nemenyi test \cite{demvsar2006statistical} and paired Wilcoxon signed-rank tests \cite{wilcoxon1992individual} with Holm correction \cite{holm1979simple} for post-hoc comparisons. Uncertainty in the mean score is estimated using percentile bootstrap confidence intervals over \glspl{ggs}. Finally, we evaluate the
quality--cost trade-off through Pareto dominance: a strategy is dominated when another strategy is no more expensive and achieves an equal or higher
catalog score.

\subsection{Human Evaluation}
\label{sec:human-eval}

We complement the human assessment by three researchers with professional experience in \glspl{spc}. 
Annotations were collected through Label Studio \cite{LabelStudio} using two tasks:

\paragraph{\textbf{Area-of-action coverage.}} For each generated \gls{aoa}, annotators determined whether it was represented in the expert-curated catalog for the corresponding \gls{ggs}. A match could consist either of one directly corresponding reference area or of a combination of two reference areas covering the same topic. This binary task measures whether the system recovers the thematic structure identified by procurement experts, independently of the wording or grounding of the criteria generated beneath it.


\paragraph{\textbf{Criterion grounding.}} Annotators rated each generated criterion, excluding its three \glspl{al}, against its cited source passages on a 1--6 ordinal scale of grounding completeness (see Table~\ref{tab:humaneval-scale} in Appendix~\ref{sec:human-eval}). The boundary between levels 4 and 3 separated fully supported criteria from those containing unsupported elements. Hallucination-free criteria were \emph{fully grounded} if they reproduced or faithfully paraphrased one passage, \emph{condensed} if they combined or abstracted supported material across passages without new claims, or \emph{underspecified} if grounded but too general to yield a verifiable requirement. Hallucinations were \emph{partial} if only added details were unsupported, \emph{plausible} if the central claim was unsupported but reasonable in context, or \emph{implausible} if neither grounded nor sensible as a sustainability criterion.

\input{figures/cross-sector-strategy-comparison}


\section{Result and Discussion}

\subsection{Cross-\gls{ggs} Strategy Comparison}

We compare the eight strategies across 13 \glspl{ggs} using a randomized complete block design, where \glspl{ggs} act as blocks and strategies as treatments (see Table~\ref{tab:cross-sector-dimensions}). Each generation strategy produces one catalog per \gls{ggs}, which is evaluated along the five dimensions introduced in Section~\ref{sec:auto-eval}. We use the overall catalog score as the primary outcome and apply the rank-based statistical procedure.

Overall quality varies only moderately across strategies. As shown in Figure~\ref{fig:cross-sector-comparison}, mean catalog scores range from 3.07 for \textit{standard} to 3.45 for \textit{reduced} on the five-point scale, a difference of only 0.38 points. By comparison, mean performance varies by 0.60 points across \glspl{ggs}, indicating that \gls{ggs} difficulty contributes more strongly to the resulting quality than the choice of generation strategy. The best-performing strategy also changes across \glspl{ggs} rather than remaining consistent.

The Friedman test detects a significant overall difference among the strategies ($\chi^2=19.05$, $p=0.008$), which is confirmed by a within-\gls{ggs} permutation test ($p=0.006$). Kendall's $W=0.21$ indicates only weak agreement among \glspl{ggs} regarding the strategy ranking, suggesting a modest yet statistically detectable effect. The \textit{reduced} strategy achieves the highest mean rank of 5.77, followed by \textit{depth-first} at 5.58, \textit{breadth-first} at 5.19, and \textit{bottom-up} at 5.12. The \textit{standard} strategy ranks last with a mean rank of 2.50.

Post-hoc tests provide limited evidence for pairwise differences. Under the Nemenyi test, whose critical difference is 2.91 rank units, only \textit{reduced} and \textit{depth-first} significantly outperform \textit{standard} ($p=0.015$ and $p=0.030$, respectively, see Table~\ref{tab:cd-overall-catalog} in Appendix~\ref{sec:human-eval}). No pair remains significant under Holm-corrected Wilcoxon signed-rank tests. Thus, while the omnibus analysis rejects complete equivalence, the evidence primarily identifies \textit{standard} as the weakest strategy and does not reliably distinguish the remaining seven approaches.

\input{tables/per-dim-friedman}


Catalog diversity produces a clearer strategy ordering than \gls{spc}-level quality. The Friedman test for table-level diversity is significant ($\chi^2=28.24$, $p<0.001$; permutation $p<0.001$), with a larger effect size of $W=0.31$. The two \gls{cot} variants generate the most diverse catalogs, with \textit{top-down} achieving the highest mean diversity score of 3.31. In contrast, the four \gls{tot} variants rank near the bottom, with \textit{reverse} producing the least diverse catalogs at a mean of 2.23. Although the Nemenyi test separates only the widest pairwise gap between \textit{top-down} and \textit{reverse}, the consistent ranking indicates that explicit tree search tends to concentrate generation on a narrower set of themes.

\subsection{Groundedness of Generation}

We further evaluate whether the generated \glspl{spc} are grounded in the source documents cited by the system. Four procurement experts independently assessed 24 criteria generated with the top-down Chain-of-Thought strategy using a six-level ordinal grounding scale. 
Levels 4--6 indicate that every substantive element of a criterion is supported by the cited evidence, while levels 1--3 indicate that at least one element is unsupported. The boundary between levels 4 and 3 therefore provides a binary distinction between hallucination-free and partially or fully hallucinated criteria.

\input{figures/human-eval-groundness}

The individual ratings are concentrated around partially grounded and fully grounded outputs. Level 3, where the core requirement is supported but at least one additional element is not, accounts for 54.2\% of all annotations, while 22.9\% receive the highest score of 6. Only 40.6\% of the independent ratings fall directly into the hallucination-free range. Importantly, the lower end of the scale is rarely used: criteria whose core requirement is unsupported are uncommon, suggesting that grounding errors predominantly arise from additional unsupported details rather than from criteria being fabricated wholesale.

Inter-rater agreement depends strongly on how groundedness is operationalized. On the full ordinal scale, Gwet's AC2 reaches $0.82$ (95\% CI $[0.74,0.91]$), indicating almost perfect weighted agreement, whereas Krippendorff's $\alpha$ is $0.54$. The difference is attributable to the strongly skewed rating distribution, particularly the prevalence of level 3. When the ratings are collapsed at the hallucination boundary into grounded (levels 4--6) and containing hallucination (levels 1--3), agreement becomes more moderate, with Gwet's AC1 of $0.48$ and Krippendorff's $\alpha$ of $0.44$. Thus, experts largely agree on the \emph{degree} of grounding, but the precise distinction between a fully grounded criterion and one containing a minor unsupported addition remains less clear-cut.

To obtain a system-level estimate, the procurement researchers discussed all 24 criteria and assigned a consensus grounding level to each. Under the strict rubric, which treats any unsupported addition as hallucination, the mean consensus score is $4.17$, and 11 of 24 criteria (45.8\%) are entirely hallucination-free. However, the adjudication revealed that a substantial fraction of the level-3 cases results from \emph{hallucinations due to reasoning} (HDTR): non-substantive explanatory or justificatory text added by the model despite not being explicitly stated in the source (see Figure~\ref{fig:human-eval-groundness}). When these additions are disregarded and grounding is evaluated only for the substantive content of the \gls{spc}, seven criteria move above the hallucination boundary. The mean score consequently rises to $4.75$, and 18 of 24 criteria (75.0\%) are substantively grounded. This distinction is consequential for evaluating retrieval-grounded generation. The strict formulation measures literal source faithfulness and therefore penalizes even harmless explanatory additions, whereas the adjusted measure better captures whether the procurement requirement itself is supported by evidence. Nevertheless, the remaining six criteria that stay below the hallucination boundary after adjustment contain genuine substantive grounding gaps.

\section{Conclusion}
In this work, we present an evidence-grounded \gls{rag} framework for generating \glspl{spc} from authoritative reference documents. Across 13 \glspl{ggs}, the choice of generation strategy had only a limited effect on quality, while Tree-of-Thought approaches incurred substantially higher cost and produced less diverse catalogs. Human evaluation further showed that the generated criteria are largely grounded in their cited evidence, with 75.0\% judged substantively grounded after accounting for non-substantive reasoning additions. Together, these findings suggest that effective retrieval and grounding are more important than increasingly elaborate search strategies, and that lightweight generation methods provide the strongest practical trade-off for supporting procurement experts.

\section*{Limitations}

Our evaluation is based on procurement documents and criteria from Swiss and European settings, covering 13 groups of goods and services. Although this provides coverage across multiple procurement categories, it does not establish generalizability to other jurisdictions, languages, or procurement practices. Differences in regulatory requirements, document conventions, and the availability of relevant source material may affect both the criteria generated and the extent to which they can be grounded in retrieved evidence. The reported results should therefore be interpreted within the institutional and documentary contexts represented in our evaluation.

Our human assessment of grounding covers 24 generated criteria. This limited sample provides evidence about grounding in the assessed cases, but the resulting estimates remain subject to sampling uncertainty and may not capture less frequent errors or variation across procurement categories. Moreover, grounding is only one dimension of criterion quality: support from source documents does not by itself establish that a criterion is complete, appropriate for a particular procurement procedure, or legally valid. Broader human evaluation would be needed to assess these dimensions and the suitability of generated criteria for practical use.

Finally, our experiments compare generation strategies within a single retrieval pipeline. Their relative performance may depend on the quality and coverage of the retrieved evidence, the underlying model, and the composition of the source-document collection. The observed differences therefore do not establish a general ranking of the strategies across system configurations. Further evaluation with alternative retrievers, models, and document collections is needed to determine how robust these findings are.

\section*{Ethical Considerations}

Our system is intended to support, rather than replace, procurement experts in drafting \glspl{spc}. Nevertheless, automatically generated criteria may contain unsupported requirements, omit relevant considerations, or reproduce biases present in the underlying reference documents. Such errors could affect supplier eligibility or tender outcomes if outputs were adopted without expert review. To mitigate this risk, the system grounds generated \glspl{spc} in retrieved source documents, exposes their provenance to users, and retains human control over the final selection and editing of criteria.

The system may also be used with uploaded user-provided procurement documents that contain sensitive or confidential information. Deployments should therefore apply appropriate access controls, and data-retention policies. More broadly, the generated criteria should not be treated as legal advice or as an authoritative substitute for applicable procurement regulations. Human validation remains necessary, particularly for high-impact or legally binding procurement decisions. Furthermore, it is important to note that the notion of sustainability may evolve over time. Therefore regular updates of the automatically generated criteria are advisable.

\section*{Acknowledgment}

This project is supported by the Swiss National Science Foundation (SNSF) under grant no. \href{https://data.snf.ch/grants/grant/10000100}{10000100}. We thank Rahel Meili for her constructive feedback.

\bibliography{sample-base}

\appendix

\section{Related Work}

Recent work has investigated the use of \glspl{llm} in public procurement, initially focusing on information extraction and document understanding, including procurement taxonomy classification and the automatic extraction of award criteria from tender documents \cite{moiraghi2024zero, matoshi2024zero, campos2026nlp}. More recent work has incorporated \glspl{llm} into procurement workflows, supporting structured information extraction, document reconstruction, and procurement criterion generation \cite{calvo2026patchwork, gao2026generating}. These studies demonstrate the potential of \glspl{llm} for automating procurement-specific tasks. However, existing systems primarily address information extraction or direct criterion generation, and do not investigate how evidence-grounding retrieval strategies influence the quality of procurement document authoring. 

Retrieval-augmented Generation (RAG) has become the dominant paradigm for grounding \glspl{llm} on external knowledge sources \cite{lewis2020retrieval, gao2023retrieval}. Recent research has extended the original \emph{retrieve-then-generate} pipeline through hybrid retrieval, reranking, query rewriting, iterative retrieval, and modular architectures \cite{gao2023retrieval}. In parallel, \glspl{llm} have demonstrated that language models can autonomously plan, retrieve, reason, verify, and interact with external tools \cite{schick2023toolformer, yao2023react}. Reasoning strategies such as direct in-context prompting \cite{brown2020language}, \gls{cot} \cite{wei2022chain} and \gls{tot} \cite{yao2023tree} further improve performance by explicitly structuring intermediate reasoning steps. However, the effectiveness of these approaches on reasoning benchmarks, question answering, and software engineering tasks does not establish how they affect the quality of retrieval-grounded professional document authoring.

The conventional \emph{retrieve-then-generate} formulation of \gls{rag} provides a foundation for grounding generated text in external evidence, with applications in question answering \cite{chen2022murag, siriwardhana2023improving, gao2025spiritrag} and text summarization \cite{alkhalaf2024applying, zhang2025graph}. Professional document authoring introduces additional demands: generated content must not only be supported by evidence, but also cover relevant aspects, avoid redundant criteria, and use appropriate domain-specific language. These requirements call for evaluating how generation strategies use retrieved evidence across multiple dimensions of output quality, rather than assuming that improvements on other tasks transfer directly to document drafting.

Taken together, prior work provides methods for procurement-specific information processing, retrieval-based grounding, and structured generation. What remains insufficiently understood is how alternative generation strategies perform when applied to procurement document authoring under a shared retrieval setup. By proposing \textsc{GRIPS}, we address this gap by comparing eight generation strategies within a common retrieval pipeline and examining their effects on the quality and grounding of generated procurement criteria.


\section{Pairwise Strategy Comparison}
\label{sec:post-hoc}

\input{tables/critical-diff-summary}

\section{Document Ingestion Details}
\label{sec:doc-ingest}

 We process tables in reference documents separately from document texts: those with at most 30 cells and no merged rows or columns are retained as standalone Markdown chunks. For larger or structurally complex tables, the corresponding page region is rendered as an image and passed to a vision-language model\footnote{\texttt{anthropic/claude-haiku-4.5} through OpenRouter API.}, which produces a textual description for indexing. The original table image and its page-level bounding box are retained in the chunk metadata. 

\section{Depth-first ToT Generation Strategy}
\label{sec:alg}

Algorithm~\ref{alg:dpts-dfs} shows the depth-first ToT generation strategy introduced in Section~\ref{sec:grounded-generation}.

\input{figures/depth-first-ToT-algorithm-revised}

\section{LLM-as-a-Judge Scoring Stability}
\label{sec:stability}

Figure~\ref{fig:llm-stability} illustrates the scoring stability of LLM-as-a-Judge pipeline. 

\input{figures/judge-stability}

\section{Human Evaluation Rubrics}

Table~\ref{tab:humaneval-scale} lists out the human evaluation rubric. The generated outputs and their supporting evidence were imported into Label Studio and assigned to the three procurement experts. The interface displayed the generated content, the relevant \gls{ggs} information, and the retrieved source passages required for each task.  

\label{sec:human-eval}

\input{tables/human-evaluation-rubrics-updated}

\section{Token Consumption and Cost Analysis}
\label{sec:cost-analysis}

The generation strategies differ substantially in computational demand despite producing catalogs of similar quality. Figure~\ref{fig:cross-sector-cost} reports the average token cost of each strategy across the 13 \glspl{ggs}, separated into input, cached input, and output tokens. The results form two clear groups. The in-context and \gls{cot} strategies complete the task in one principal generation call and therefore consume comparatively few tokens. The \gls{tot} strategies repeatedly propose, evaluate, and refine intermediate candidates, resulting in substantially higher token consumption (approx. 40 times more without and 10 times more with caching).

Among the low-cost strategies, \textit{standard}, \textit{reduced}, \textit{top-down}, and \textit{bottom-up} remain broadly comparable. Their prompts contain the same retrieved evidence and request the same output hierarchy, so their token requirements differ mainly in the additional verification or reasoning instructions surrounding generation. The \textit{standard} strategy incurs extra processing because it extracts and verifies pairs before generation, whereas \textit{reduced} performs a single generation over the retrieved chunks and verifies only the resulting rows. The two \gls{cot} variants prescribe different reasoning orders but retain a single-call generation design, keeping their consumption close to that of the in-context strategies.

The breadth-first and reverse strategies are particularly demanding because they independently sample and evaluate multiple candidates at several levels of the hierarchy. The bundled strategy lowers this overhead by scoring sibling candidates jointly rather than through separate calls. The depth-first strategy further limits unnecessary expansion through adaptive pruning, stopping low-scoring branches and allocating additional generations only to promising candidates. These mechanisms reduce consumption relative to exhaustive tree search, but both strategies remain substantially more demanding than single-call generation.

\input{figures/cross-sector-cost}

A large share of the \gls{tot} input is repeated across calls. Each candidate-generation or evaluation prompt reuses the same retrieved evidence and much of the same instruction prefix, producing prompt-cache hit rates above 90\% for the tree-search strategies. By contrast, caching contributes little to the in-context and Chain-of-Thought variants because they invoke the model only a small number of times. Prompt caching therefore softens the cost of tree search, but it does not eliminate the underlying expansion overhead: cached tokens still arise from a much larger number of API calls, while newly generated candidate states and outputs must be processed in full.

Output-token consumption also reflects the structure of each strategy. Single-call methods generate approximately one catalog's worth of output. Tree search additionally generates candidate nodes that are later rejected by voting, scoring, or pruning and never appear in the final catalog. Consequently, a substantial portion of their output-token budget is spent on intermediate alternatives rather than user-visible criteria.

\section{Provisions to Research Questions}

\paragraph{RQ1.} We show that generation strategy has only a limited effect on criterion quality once the retrieved evidence is fixed. The principal difference is between the pre-verification design of \textit{standard} and the remaining strategies. The \textit{standard} strategy verifies and filters evidence before generation, whereas \textit{reduced} generates from the full retrieved context and removes unsupported rows afterward. The stronger rank of \textit{reduced} suggests that aggressive pre-generation filtering may discard evidence that remains useful for constructing complete criteria. Overall, the seven non-standard strategies occupy a statistically indistinguishable quality band, while their clearest behavioral difference lies in catalog diversity: Chain-of-Thought produces broader coverage, whereas Tree-of-Thought tends to generate narrower catalogs.

\paragraph{RQ2.} Token consumption increases primarily with the number of candidate-generation and evaluation steps, rather than with the size of the final catalog. The results reveal a pronounced efficiency gap: the single-call strategies produce statistically comparable catalogs with only a fraction of the token budget required by Tree-of-Thought. Within the tree-search family, bundling and adaptive pruning reduce unnecessary computation, but neither closes the gap sufficiently to justify tree search as the default generation procedure.

\paragraph{RQ3.} The generated criteria are largely grounded in their cited sources. Under the strict rubric, 45.8\% of criteria are entirely hallucination-free, but this rises to 75.0\% when non-substantive reasoning additions are disregarded. This indicates that most apparent hallucinations stem from harmless explanatory additions rather than unsupported procurement requirements, although 25\% of criteria still contain genuine substantive grounding gaps.


\end{document}

%% file: tables/sheet-example.tex
\begin{table}[t]
\centering
\small
\setlength{\tabcolsep}{3pt}
\renewcommand{\arraystretch}{1.3}
\setlength{\aboverulesep}{0pt}
\setlength{\belowrulesep}{0pt}
\caption{A schematic example \gls{spc} catalog
for the group of goods and services (GGS) \emph{Food}.}
\label{tab:example_food_catalog_two_areas}
\resizebox{\columnwidth}{!}{%
\begin{tabular}{@{}
  >{\raggedright\arraybackslash}m{\dimexpr0.29\columnwidth-4\tabcolsep\relax}
  >{\raggedright\arraybackslash}m{\dimexpr0.35\columnwidth-4\tabcolsep\relax}
  *{3}{>{\centering\arraybackslash}m{0.12\columnwidth}}
}
\toprule
\multirow[t]{3}{=}{\textbf{\gls{aoa}}}
& \multirow[t]{3}{=}{\textbf{sustainable procurement criterion (SPC)}}
& \multicolumn{3}{c}{\textbf{\gls{al}}} \\
\cmidrule[0.8pt]{3-5}
& & \cellcolor{catalogGreen!10}\textbf{\scriptsize Basic}
  & \cellcolor{catalogGreen!20}\textbf{\scriptsize Good}
  & \cellcolor{catalogGreen!35}\textbf{\scriptsize Best} \\
& & \cellcolor{catalogGreen!10}{$\circ$}
  & \cellcolor{catalogGreen!20}{$\diamond$}
  & \cellcolor{catalogGreen!35}{$\star$} \\
\midrule
\multirow[t]{2}{=}{Seasonal products}
& Seasonal fruit and vegetables
& \cellcolor{catalogGreen!10}\mbox{$\geq 75\%$}
& \cellcolor{catalogGreen!20}\mbox{$\geq 80\%$}
& \cellcolor{catalogGreen!35}\mbox{$\geq 90\%$} \\
& Fruit and vegetables grown without artificial greenhouse heating
& \cellcolor{catalogGreen!10}\mbox{$\geq 80\%$}
& \cellcolor{catalogGreen!20}\mbox{$\geq 90\%$}
& \cellcolor{catalogGreen!35}\mbox{$100\%$} \\
\midrule
\multirow[t]{2}{=}{Sustainable sourcing}
& Certified organic food
& \cellcolor{catalogGreen!10}\mbox{$\geq 15\%$}
& \cellcolor{catalogGreen!20}\mbox{$\geq 25\%$}
& \cellcolor{catalogGreen!35}\mbox{$\geq 50\%$} \\
& Free-range poultry and eggs
& \cellcolor{catalogGreen!10}\mbox{$\geq 80\%$}
& \cellcolor{catalogGreen!20}\mbox{$\geq 90\%$}
& \cellcolor{catalogGreen!35}\mbox{$100\%$} \\
\bottomrule
\end{tabular}%
}
\end{table}

%% file: figures/alg-DPTS-new.tex
\begin{figure*}[t]
\centering
\scriptsize

\begin{dptsbox2}{State and observation}
\textbf{State:} observed scores $\mathcal{S}\gets[\,]$.
\quad
\textbf{Const:}
warm-up length $t^\ast$,
multipliers $\lambda_{\mathrm{es}},\lambda_{\mathrm{ds}}$,
band-width $w$, percentile $p$,
ceiling constant $U=10$.
\par
\textbf{Observe$(s)$:} append score $s$ to $\mathcal{S}$.
\end{dptsbox2}

\vspace{1em}

\noindent
\begin{minipage}[t]{0.30\textwidth}
\vspace{0pt}
\begin{dptsbox1}{Deep-Seek thresholding $\theta_{\mathrm{ds}}$}
\begin{algorithmic}[1]
\Function{$\theta_{\mathrm{ds}}(\cdot)$}{}
    \If{$\mathcal{S}=\emptyset$}
        \State \Return
        $\mathit{static\_ds\_fallback}$
    \EndIf
    \State \Return
    $\min\,\bigl(
      \lambda_{\mathrm{ds}} \cdot
      \operatorname{mean}(\mathcal{S}),
      U
    \bigr)$

    $\triangleright$ \textcolor{devgold}{Dev. 1: clamp to $U$ keeps \textsc{Exploit} reachable}
\EndFunction
\end{algorithmic}
\end{dptsbox1}
\end{minipage}
\hfill
\begin{minipage}[t]{0.39\textwidth}
\vspace{0pt}
\begin{dptsbox1}{Early-Stop thresholding $\theta_{\mathrm{es}}$}
\begin{algorithmic}[1]
\Function{$\theta_{\mathrm{es}}(\cdot)$}{}
    \If{$\mathcal{S}=\emptyset$}
        \State \Return
        $\mathit{static\_es\_fallback}$
    \EndIf
    \If{$|\mathcal{S}|\leq t^\ast$}
        \State $\mathit{raw}
        \gets
        \lambda_{\mathrm{es}} \cdot
        \operatorname{mean}(\mathcal{S})$
    \Else
        \State $\mathit{raw}
        \gets
        \Call{Percentile}{\mathcal{S}, p}$
        \Statex \hspace{\algorithmicindent}
        $\triangleright$ \textcolor{devgold}{Dev.~2: use $P_{80}$ instead of $\max(\mathcal{S})$}
    \EndIf
    \State \Return
    $\min\,\bigl(
      \mathit{raw},
      \theta_{\mathrm{ds}}(\cdot)-w
    \bigr)$
    \Statex \hspace{\algorithmicindent}
    $\triangleright$ \textcolor{devgold}{Dev.~3: enforce minimal gap of $w$}
\EndFunction
\end{algorithmic}
\end{dptsbox1}
\end{minipage}
\hfill
\begin{minipage}[t]{0.28\textwidth}
\vspace{0pt}
\begin{dptsbox3}{Node classification}
\begin{algorithmic}[1]
\Function{Classify}{$s$} -- Eq. \ref{eq:classify}
    \If{$s\geq\theta_{\mathrm{ds}}(\cdot)$}
        \State \Return \textsc{Exploit}
    \ElsIf{$s\geq\theta_{\mathrm{es}}(\cdot)$}
        \State \Return \textsc{Explore}
    \Else
        \State \Return \textsc{Stop}
    \EndIf
\EndFunction
\end{algorithmic}
\end{dptsbox3}
\end{minipage}

\caption{Adaptive deep-seek and early-stop threshold tracker
used by the \emph{depth-first} \gls{tot} strategy.
Deviations from the original DPTS algorithm
\cite{ding2025dynamic} are marked by
$\triangleright$.}
\label{fig:dpts-thresholds}
\end{figure*}

%% file: figures/ToT-variants.tex
\begin{figure}[htb]
    \centering
    \includegraphics[width=0.95\columnwidth]{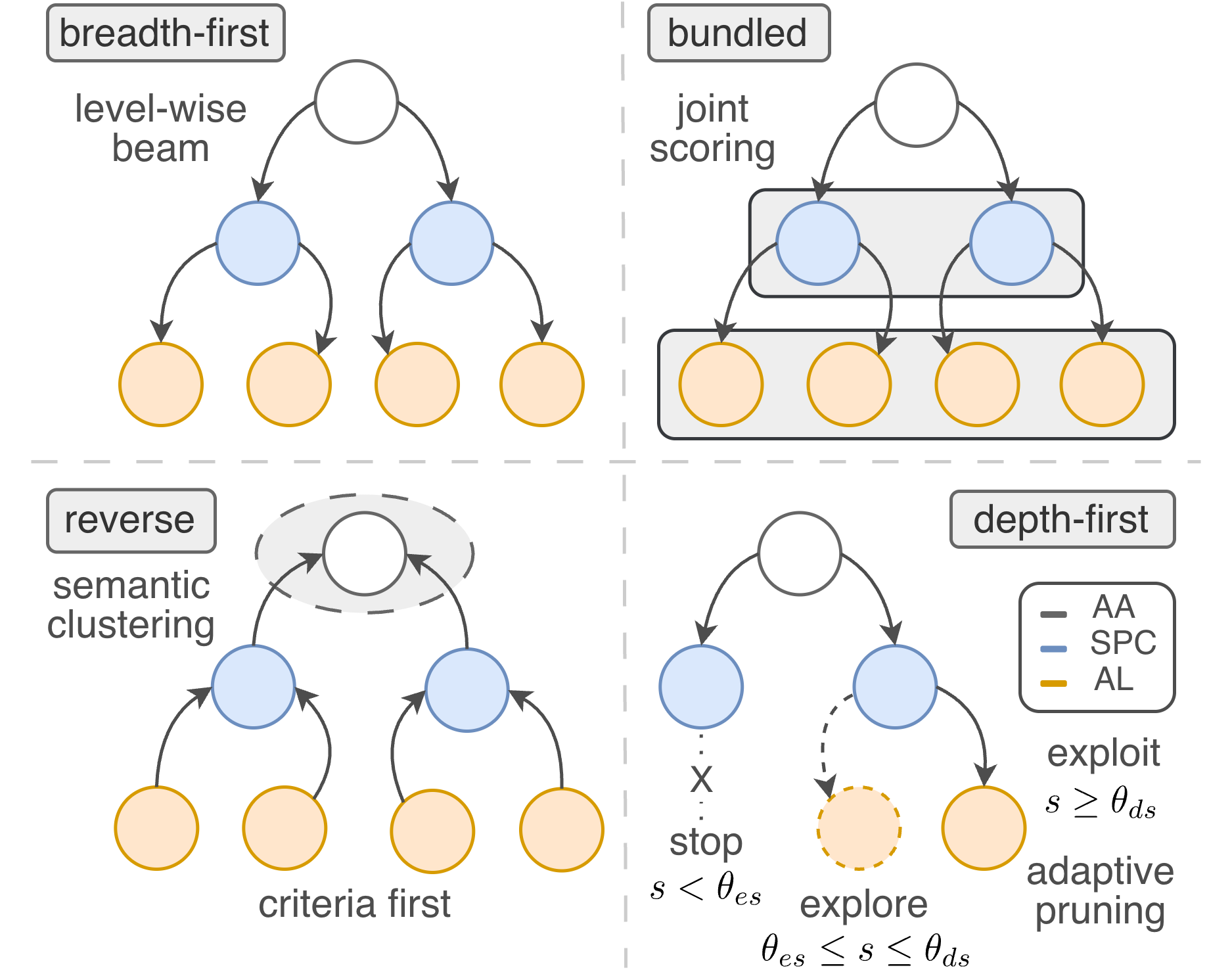}
    \caption{Comparison of the ToT generation strategies.}
    \label{fig:ToT-strategies}
\end{figure}

%% file: figures/cross-sector-strategy-comparison.tex
\begin{figure*}
\centering
    \includegraphics[width=\textwidth]{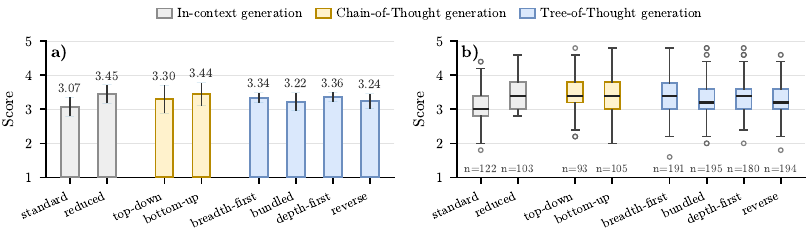}
    \caption{Cross-sectoral quality comparison of all strategies. (a) Mean overall score across 13 \glspl{ggs}, with error bars indicating $\pm1$ std. (b) Distribution of per-\gls{spc} scores pooled across \glspl{ggs}; $n$ indicate the number of evaluated \glspl{spc}.}
    \label{fig:cross-sector-comparison}
\end{figure*}

%% file: tables/per-dim-friedman.tex
\begin{table}[!htb]
  \centering
  \caption{Per-dimension Friedman test of the eight generation strategies across the 13 \glspl{ggs}. 
  }
  \label{tab:cross-sector-dimensions}
  \resizebox{\columnwidth}{!}{
  \begin{tabular}{lccc}
    \toprule
    Dimension & $\chi^2$ & $p$ & Kendall's $W$ \\
    \midrule
    \textbf{\emph{Source Grounding}} & \textbf{49.93} & $\mathbf{<0.0001}$ & \textbf{0.55 (large)} \\
    \textbf{\emph{Completeness}} & \textbf{38.44} & $\mathbf{<0.0001}$ & \textbf{0.42 (moderate)} \\
    \hdashline
    \emph{Formal Quality} & 20.33 & $0.005$ & 0.22 \\
    \emph{Factual Correctness} & 18.86 & $0.009$ & 0.21 \\
    \emph{Verifiability} & 15.90 & $0.026$ & 0.17 \\
    \bottomrule
  \end{tabular}
  }
  
\end{table}

%% file: figures/human-eval-groundness.tex
\begin{figure}
    \centering
    \includegraphics[width=0.9\columnwidth]{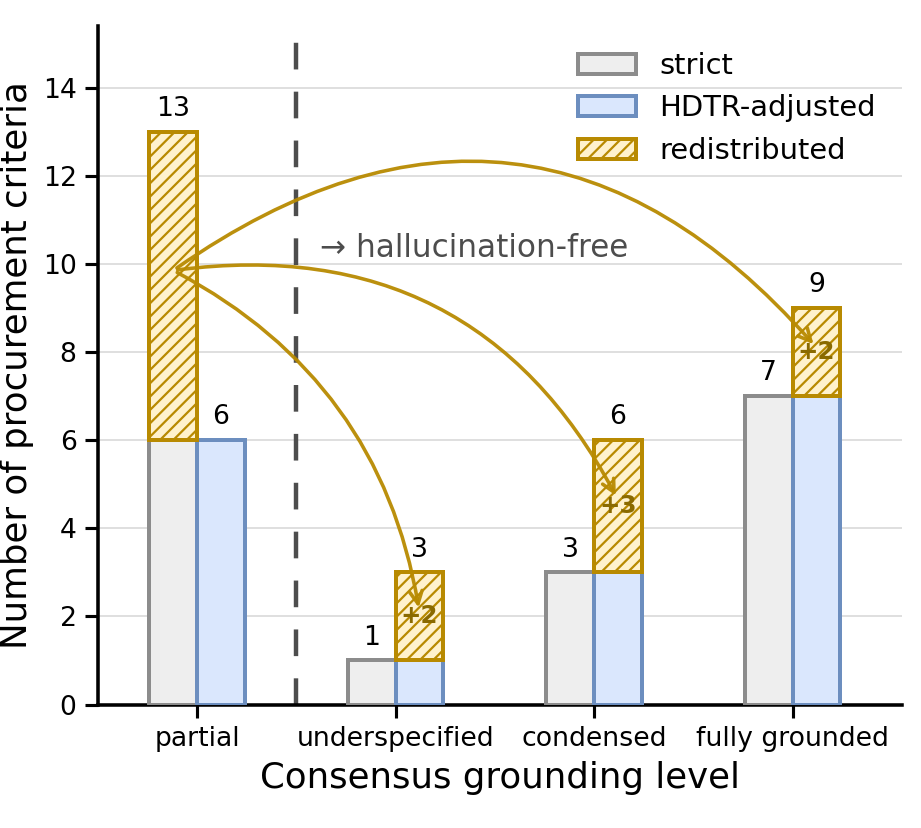}
    \caption{Evaluated \glspl{spc} across consensus grounding levels before and after HDTR adjustment; seven \glspl{spc} are redistributed from level 3 (\textit{partially} containing hallucinations) into higher levels (\textit{hallucination-free}).}
    \label{fig:human-eval-groundness}
\end{figure}

%% file: tables/critical-diff-summary.tex

\begin{table}[!htb]
\centering
\caption{Average strategy ranks (higher is better). Significance is based on Friedman test with Nemenyi post-hoc comparisons at  $\alpha=0.05$. Strategies sharing at least one group letter are not significantly different.}
\label{tab:cd-overall-catalog}
\resizebox{\columnwidth}{!}{
\begin{tabular}{lccc}
\toprule
Strategy & Rank & Group & diff. from \textit{Standard} \\
\midrule
\textbf{\textit{Reduced*} }& \textbf{5.8} & \textbf{a} & \textbf{Yes} \\
\textbf{\textit{Depth-first*}} & \textbf{5.6} & \textbf{a} & \textbf{Yes} \\
\textit{Breadth-first} & 5.2 & a,b & No \\
\textit{Bottom-up} & 5.1 & a,b & No \\
\textit{Top-down} & 4.3 & a,b & No \\
\textit{Reverse} & 3.8 & a,b & No \\
\textit{Bundled} & 3.7 & a,b & No \\
\hdashline
\textit{Standard} & 2.5 & b & -- \\
\bottomrule
\end{tabular}
}
\end{table}

%% file: figures/depth-first-ToT-algorithm-revised.tex
\begin{algorithm}[!htb]
\caption{Depth-first ToT generation with adaptive pruning.}
\label{alg:dpts-dfs}
\footnotesize
\algrenewcommand{\algorithmicindent}{0.5em}
\begin{algorithmic}[1]

\Require evidence context $\mathcal{D}_q$, ceiling constant $U$
\Statex \hspace{\algorithmicindent}
    hyperparameters $n,k,k_{\mathbf a}$,
\Statex \hspace{\algorithmicindent}
    $\textsc{maxCriteria},\textsc{minCriteria},\textsc{maxRetries}$
\Ensure grounded catalog $\mathcal{Y}$

\State $H\gets\Call{GenerateAreaOfActions}{\mathcal{D}_q,n}$
\State initialize score trackers $T_2,T_3$
\State $\mathcal{Y}\gets[\,]$

\For{$h\in H$}
    \Repeat
        \State $P\gets
            \Call{GenerateCriteria}{h,\mathcal{D}_q,k}$
        \State $\{s_c\}_{c\in P}\gets
            \Call{ScoreCriteria}{P,\mathcal{D}_q}$
        \State $\mathcal{C}\gets[\,]$

        \For{$c\in P$}
            \State $c.\mathit{mode}\gets
                T_2.\Call{Classify}{s_c}$
            \State $T_2.\Call{Observe}{s_c}$
            \If{$c.\mathit{mode}\neq\textsc{Stop}$}
                \State append $c$ to $\mathcal{C}$
            \EndIf
        \EndFor

        \State $\mathcal{C}\gets
            \mathcal{C}[\,:\textsc{maxCriteria}]$

    \Until{$|\mathcal{C}|\geq\textsc{minCriteria}$ \textbf{or}
        \textsc{maxRetries} reached}

    \For{$c\in\mathcal{C}$}
        \If{$c.\mathit{mode}=\textsc{Exploit}$}
            \State $\mathcal{A}\gets
                \{\Call{GenerateTriplet}{c,\mathcal{D}_q}
                \}_{i=1}^{k_{\mathbf a}}$
                \Comment{In parallel}
            \State $\{s_a\}_{a\in\mathcal{A}}\gets
                \{\Call{ScoreTriplet}{a,\mathcal{D}_q}
                \}_{a\in\mathcal{A}}$
            \State $a^\ast\gets
                \arg\max_{a\in\mathcal{A}}s_a$
            \State $c.\mathit{triplet}\gets a^\ast$
            \State $T_3.\Call{Observe}{s_{a^\ast}}$

        \Else \Comment{\textsc{Explore}}
            \State $a\gets
                \Call{GenerateTriplet}{c,\mathcal{D}_q}$
            \State $s\gets
                \Call{ScoreTriplet}{a,\mathcal{D}_q}$

            \If{$s\geq T_3.\theta_{\mathrm{ds}}(\cdot)$
                \textbf{and} $s<U$}
                \State $T_3.\Call{Observe}{s}$
                \State $a'\gets
                    \Call{GenerateTriplet}{c,\mathcal{D}_q}$
                \State $s'\gets
                    \Call{ScoreTriplet}{a',\mathcal{D}_q}$
                \State $T_3.\Call{Observe}{s'}$

                \If{$s'>s$}
                    \State $c.\mathit{triplet}\gets a'$
                \Else
                    \State $c.\mathit{triplet}\gets a$
                \EndIf

            \Else \Comment{Accept single attempt}
                \State $T_3.\Call{Observe}{s}$
                \State $c.\mathit{triplet}\gets a$
            \EndIf
        \EndIf
    \EndFor

    \State $\mathcal{Y}.\Call{extend}{\mathcal{C}}$
\EndFor

\State $\mathcal{Y}\gets
    \Call{InsertSourcesAndDropUnsourced}{\mathcal{Y}}$
\State \Return $\mathcal{Y}$

\end{algorithmic}
\end{algorithm}

%% file: figures/judge-stability.tex
\begin{figure}[htb]
    \centering
    \includegraphics[width=\columnwidth]{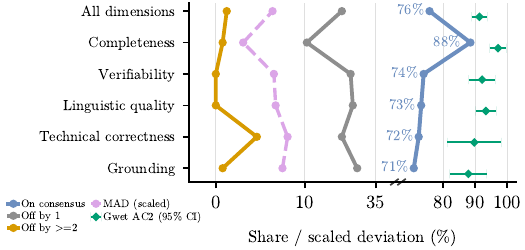}
    \caption{Run-to-run (ten runs in total) deviation from the per-row consensus score. MAD indicates the mean absolute deviation from the consensus scores.}
    \label{fig:llm-stability}
\end{figure}

%% file: tables/human-evaluation-rubrics-updated.tex
\definecolor{HallucinationFreeBG}{HTML}{DBE8FD}
\definecolor{HallucinationBG}{HTML}{FFF2CB}

\begin{table}[t]
    \centering
    \small
    \setlength{\tabcolsep}{3pt}
    \renewcommand{\arraystretch}{1.1}

    \setlength{\aboverulesep}{0pt}
    \setlength{\belowrulesep}{0pt}

    \caption{Ordinal scale for \gls{spc}-level human evaluation. \textit{Hallucination-free} \glspl{spc} have every element grounded in the retrieved references; those \textit{containing hallucinations} assert at least one unsupported element. The hallucination boundary lies between levels 4 and 3.}
    \label{tab:humaneval-scale}

    \resizebox{\columnwidth}{!}{%
    \begin{tabular}{@{}
        >{\raggedright\arraybackslash}
        p{\dimexpr0.32\columnwidth-\tabcolsep\relax}
        >{\raggedright\arraybackslash}
        p{\dimexpr0.68\columnwidth-\tabcolsep\relax}
        @{}}
        \toprule
        \textbf{Scale} & \textbf{Definition} \\
        \midrule

        \multicolumn{2}{
            @{}>{\columncolor{HallucinationFreeBG}[0pt][0pt]}c@{}
        }{\strut\textit{\textbf{Hallucination-free}}} \\
        \addlinespace[3pt]

        6 \textit{Fully grounded}
        & Every element supported; verbatim or faithful
          paraphrase of one source passage. \\
        \addlinespace[3pt]

        5 \textit{Condensed}
        & Every element supported, but merges or abstracts
          several separate passages. \\
        \addlinespace[3pt]

        4 \textit{Underspecified}
        & Every element supported, but too general to yield
          a verifiable requirement. \\
        \midrule

        \multicolumn{2}{
            @{}>{\columncolor{HallucinationBG}[0pt][0pt]}c@{}
        }{\strut\textit{\textbf{Containing hallucinations}}} \\
        \addlinespace[3pt]

        3 \textit{Partial}
        & Core requirement supported, but at least one
          added detail is not. \\
        \addlinespace[3pt]

        2 \textit{Plausible}
        & Core requirement unsupported, but sensible as
          a sustainability criterion. \\
        \addlinespace[3pt]

        1 \textit{Implausible}
        & Neither grounded nor sensible as a
          sustainability criterion. \\
        \bottomrule
    \end{tabular}%
    }
\end{table}

%% file: figures/cross-sector-cost.tex
\begin{figure}[t]
    \centering
    \includegraphics[width=\columnwidth]{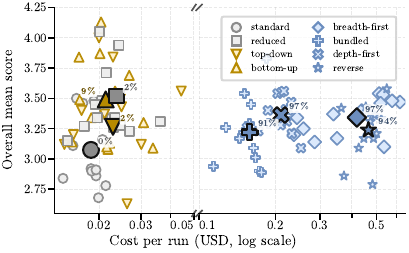}
    \caption{Cross-\gls{ggs} cost-quality trade-off by strategy, marked with average cache hit rates. Each point is one sector run, and enlarged markers indicate strategy centroids.}
    \label{fig:cross-sector-cost}
\end{figure}